\documentclass[sigconf,nonacm,acmthm=false]{acmart}
\usepackage{algorithm}
\usepackage[noend]{algpseudocode}
\usepackage{graphicx}
\usepackage[group-separator={,},group-minimum-digits=4]{siunitx}

\newcommand{\Sol}{\mathcal{F}}
\newcommand{\ch}{\operatorname{ch}}
\newcommand{\owner}{\operatorname{owner}}
\newcommand{\Live}{\operatorname{Live}}
\newcommand{\live}{\mathrm{live}}
\algrenewcommand\algorithmicindent{1em}

\theoremstyle{acmplain}
\newtheorem{theorem}{Theorem}
\newtheorem{proposition}{Proposition}

\newtheorem{corollary}{Corollary}
\theoremstyle{acmdefinition}
\newtheorem{definition}{Definition}

\newcommand{\FullAcyclicAfter}{12}
\newcommand{\FullAcyclicAfterLD}{10}
\newcommand{\FullResidualCertified}{58}

\newcommand{\FullMaxReduction}{94.7}
\newcommand{\FullMaxReductionName}{FlexC/flexc\_fe}
\newcommand{\FullCyclicMedianReduction}{3.4}
\newcommand{\NasRnnCyclicAfterLD}{17178}
\newcommand{\NasRnnRootDead}{3120}
\newcommand{\NasRnnRootLive}{54080}
\newcommand{\SmallGraphCount}{1062}

\newcommand{\SmallResidualGraphs}{34}
\newcommand{\FamilyGraphCount}{33}
\newcommand{\RewriteCount}{24}
\newcommand{\RandomCount}{1000}

\newcommand{\BenchTotal}{87}

\newcommand{\BenchNodes}{8{,}281{,}865}
\newcommand{\BenchLDPercent}{8.2}

\newcommand{\BenchCyclic}{70}

\newcommand{\BenchCycReduction}{58.7}

\newcommand{\BenchMedianLDSeconds}{0.18}

\newcommand{\BenchLDSelfPercent}{7.7}
\newcommand{\BenchLDPairPercent}{90.7}
\newcommand{\BenchLDOtherPercent}{1.6}
\newcommand{\BenchCycWithLD}{44}

\newcommand{\BenchSlowestName}{tensat/nasrnn}
\newcommand{\BenchSlowestSeconds}{418.8}
\newcommand{\BenchSlowestNodes}{57{,}800}

\newcommand{\XSolveCount}{59}

\newcommand{\XAcycTotalZero}{2389023}
\newcommand{\XAcycTotalOne}{981657}
\newcommand{\XAcycReduction}{58.9}
\newcommand{\XEZeroOpt}{49}
\newcommand{\XEOneOpt}{49}
\newcommand{\XBothOpt}{48}
\newcommand{\XSpeedupMedian}{1.17}

\newcommand{\XBoolEMulTimeZero}{12.8}
\newcommand{\XBoolEMulTimeOne}{9.0}
\newcommand{\XBoolEMulTimeTwo}{8.5}

\newcommand{\XBaseDeletedLive}{32321}
\newcommand{\XBaseDeletedLiveGraphs}{47}
\newcommand{\XLossySmallGraphs}{52}
\newcommand{\XLossySolKeptPercent}{34.8}
\newcommand{\XLossyOptLostPercent}{21.1}
\newcommand{\XLossyMaxGap}{400.0}
\newcommand{\XScaleWholeTimeout}{5}
\newcommand{\XScaleMaxRatio}{1566}
\newcommand{\XUptime}{83}
\newcommand{\XBaseGapGraphs}{8}
\newcommand{\XBaseComparable}{40}

\newcommand{\XBaseInfeasible}{14}

\newcommand{\FExactGraphs}{59}
\newcommand{\FCyclicGraphs}{60}

\newcommand{\FRemovablePercent}{60.16}
\newcommand{\FPtwoShare}{99.7}

\newcommand{\FUnknownNodes}{6}

\usepackage{tcolorbox}
\tcbuselibrary{skins,breakable}

\newtcolorbox{formaldefinition}{
    enhanced,
    breakable,
    colback=white,
    frame hidden,
    borderline west={0.7pt}{0pt}{black!55},
    sharp corners,
    boxrule=0pt,
    boxsep=0pt,
    left=6pt,
    right=3pt,
    top=2pt,
    bottom=2pt,
    before skip=5pt,
    after skip=5pt,
    width=\linewidth
}

\newtcolorbox{formalresult}{
    enhanced,
    breakable,
    colback=white,
    colframe=black,
    boxrule=0.5pt,
    sharp corners,
    boxsep=0pt,
    left=5pt,
    right=5pt,
    top=3pt,
    bottom=3pt,
    before skip=6pt,
    after skip=6pt,
    width=\linewidth
}

\begin{document}
\title[Not All E-Graph Cycles Are Equal]{Not All E-Graph Cycles Are Equal: Identifying Removable Cycles for Extraction}

\author{Bin Sun}
\affiliation{%
  \institution{State Key Lab of Processors, Institute of Computing Technology, Chinese Academy of Sciences}
  \city{Beijing}\country{China}}
\affiliation{%
  \institution{University of Chinese Academy of Sciences}
  \city{Beijing}\country{China}}
\email{sunbin23@mails.ucas.ac.cn}

\author{Jing Ye}
\affiliation{%
  \institution{State Key Lab of Processors, Institute of Computing Technology, Chinese Academy of Sciences}
  \city{Beijing}\country{China}}
\affiliation{%
  \institution{University of Chinese Academy of Sciences}
  \city{Beijing}\country{China}}
\affiliation{%
  \institution{CASTEST Co., Ltd.}
  \country{China}}
\email{yejing@ict.ac.cn}

\author{Huawei Li}
\affiliation{%
  \institution{State Key Lab of Processors, Institute of Computing Technology, Chinese Academy of Sciences}
  \city{Beijing}\country{China}}
\affiliation{%
  \institution{University of Chinese Academy of Sciences}
  \city{Beijing}\country{China}}
\affiliation{%
  \institution{CASTEST Co., Ltd.}
  \country{China}}
\email{lihuawei@ict.ac.cn}

\renewcommand{\shortauthors}{Sun et al.}

\begin{abstract}
E-graph extraction requires an acyclic program, yet equality saturation naturally introduces cycles. Existing extractors either enforce acyclicity at additional solving cost or break cycles heuristically, potentially discarding optimal solutions. We show that \emph{not all e-graph cycles are equal}. Some cycles can be eliminated losslessly by removing e-nodes that are intrinsically unrealizable (\emph{local-dead}) or cannot participate in any legal extraction of the designated root (\emph{root-context-dead}). The remaining cycles encode incompatible dependency orders among individually legal extractions, a property we call \emph{topological choice freedom}. Breaking any such residual cycle through e-node deletion necessarily sacrifices a legal extraction. We formalize this distinction by establishing a bijection between legal DAG extractions and inclusion-minimal B-hyperpaths in a directed B-hypergraph, reducing dead-node identification to established hypernetwork problems. Local-dead e-nodes can be identified in polynomial time, while exact root-context analysis takes linear time on acyclic e-graphs but is NP-hard in general. Exhaustive validation on \SmallGraphCount{} small e-graphs confirms that semantic pruning preserves every legal extraction. Across the \BenchTotal{} real e-graphs from the XEG evaluation, local-dead removal eliminates \BenchLDPercent\% of all e-nodes, and lossless pruning makes \FullAcyclicAfter{} of the \BenchCyclic{} cyclic e-graphs entirely acyclic. Our implementation is publicly available at \url{https://github.com/ZenuSunB/Eclear}.
\end{abstract}


\maketitle

\begin{figure*}[t]
\centering
\includegraphics{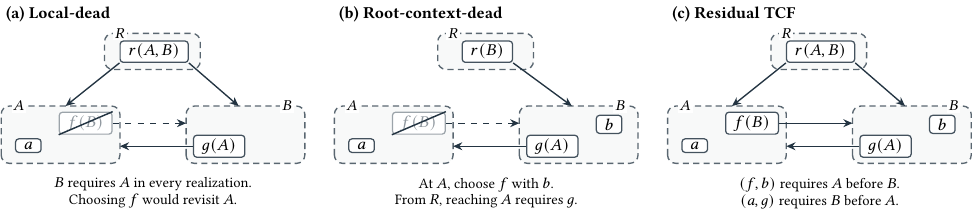}
\caption{Three meanings of the same projected cycle
$A\rightleftarrows B$.
(a) LD: $f(B)$ cannot occur in any legal extraction.
(b) RCD: $f(B)$ is locally extractable but unusable from $R$.
(c) Residual: legal extractions admit opposing dependency
orders (TCF). Dashed boxes denote e-classes, solid boxes
denote e-nodes, and struck-through nodes are pruned.}
\Description{Three e-graphs with the same class-level cycle
between A and B. The first two contain a removable e-node
f(B), while the third admits legal extractions with
opposite dependency directions.}
\label{fig:cases}
\end{figure*}

\section{Introduction}

Equality saturation~\cite{tate,egg} explores equivalent programs by representing them compactly in an e-graph, where each \emph{e-class} collects equivalent terms and each \emph{e-node} represents an operator applied to child e-classes. \emph{Extraction} selects one e-node from each e-class needed to construct an output program. Under the widely used DAG cost model, shared subterms are paid for only once, and the selected dependencies must form a directed acyclic graph (DAG)~\cite{tensat,sun,xeg}. The e-graph itself, however, need not be acyclic. Cycles arise naturally during equality saturation: even a simple identity rewrite such as $x\cdot1\to x$ creates a self-dependency when the two terms are merged into the same e-class.

Cycles complicate exact DAG extraction, which is already NP-hard and hard to approximate~\cite{goharshady}. Exact extractors enforce acyclicity through topological order variables or explicit constraints on cycles, whose number can grow exponentially~\cite{tensat,he,smoothe,xeg}. To reduce this overhead, several extractors restrict the search space by breaking cycles before or during solving~\cite{tensat,xeg,cristal}. Such restrictions can be lossy~\cite{smoothe}: for example, XEG reports better solutions on some benchmark families when its acyclic search-space restriction is disabled, because the restriction eliminates potentially useful e-nodes~\cite{xeg}. Existing lossless preprocessing techniques, on the other hand, largely rely on local simplification rules~\cite{hansen,sun} (Sec.~\ref{sec:bg-cycles}). An extractor today must either pay for every cycle or risk losing the optimum.

We therefore ask a fundamental question independent of solvers and cost models: \emph{which cycles can be removed without losing any legal extraction, and which encode choices that must be preserved?} Our key observation is that \emph{not all e-graph cycles are semantically equivalent}. The class dependency graph, which contains an edge $A\to B$ whenever some e-node in $A$ depends on $B$, captures potential dependencies but loses both the alternatives within an e-class (OR) and the simultaneous dependencies of an e-node (AND). Consequently, topologically identical cycles can have fundamentally different implications for extraction.

Fig.~\ref{fig:cases} illustrates this distinction through three e-graphs containing the same class cycle $A\rightleftarrows B$. In (a), selecting $f(B)$ inevitably creates a cycle because $B$ can only be computed from $A$. We call such an e-node \emph{local-dead} (LD): it cannot belong to any legal extraction, even when its own e-class is the root. In (b), $f(B)$ is locally realizable, but reaching its e-class from the designated root $R$ requires selecting $g(A)$, which conflicts with $f(B)$. We call such an e-node \emph{root-context-dead} (RCD): it is locally realizable but cannot participate in any legal extraction of the designated root. In (c), every e-node belongs to some legal extraction, yet the two extractions $\{r,f,b\}$ and $\{r,a,g\}$ impose opposite dependency orders on $A$ and $B$. The cycle therefore encodes incompatible but individually legal computational structures, a property we call \emph{topological choice freedom} (TCF). We call cycles that survive the removal of all dead e-nodes \emph{residual cycles}. While the cycles in (a) and (b) can be eliminated without losing any legal extraction, breaking the residual cycle in (c) by deleting e-nodes necessarily sacrifices at least one legal solution.

To distinguish these cases systematically, we draw on established directed hypergraph theory. We model an e-graph as a directed B-hypergraph~\cite{gallo}, where each e-node corresponds to a hyperarc from its child e-classes to its owning e-class. The tail of a hyperarc captures the AND semantics of an e-node, while alternative hyperarcs entering the same vertex capture the OR semantics of an e-class. We establish a correspondence between legal DAG extractions and inclusion-minimal B-hyperpaths from a virtual source to the designated root. This correspondence enables us to leverage \emph{hypernetworks}~\cite{vol,pret}, which aggregate hyperpaths, to characterize exactly which e-nodes can participate in legal extractions. In particular, LD e-nodes are precisely those excluded from the source hypernetwork, while RCD e-nodes are those retained in the source hypernetwork but excluded from the source-to-root hypernetwork. Removing these dead e-nodes preserves the entire legal extraction space, leaving only residual cycles that encode genuine topological choices.

Our contributions are:
\begin{itemize}
    \item \emph{Semantic cycle classification.} We distinguish LD-removable, RCD-removable, and residual cycles, establishing when lossless cycle removal is possible (Sec.~\ref{sec:model}).

    \item \emph{B-hyperpath modeling and exact pruning.} We connect legal extractions to B-hyperpaths and leverage hypernetwork theory to identify LD e-nodes in $O(|C|L)$ time and RCD e-nodes in $O(L)$ time on acyclic graphs, with NP-hardness in the general root-context case (Secs.~\ref{sec:model} and~\ref{sec:alg}).

    \item \emph{Experimental evaluation.} We verify losslessness on \SmallGraphCount{} small e-graphs and evaluate cycle origins, removability, and extraction performance on \BenchTotal{} XEG benchmarks (Sec.~\ref{sec:exp}).
\end{itemize}

\section{Background}\label{sec:background}
\subsection{Cycles in E-Graph Extraction}\label{sec:bg-cycles}

Existing extractors handle cycles through explicit acyclicity constraints, heuristic cycle removal, or lossless simplification.

\textbf{Enforcing acyclicity.} Exact extractors typically introduce Boolean e-node selection variables and integer e-class order variables, requiring $t_A<t_B$ whenever a selected e-node of $A$ uses $B$~\cite{tensat,eboost}. He et~al.\ instead forbid simultaneous selections forming a cycle~\cite{he}, but the number of cycles can grow exponentially, and their enumeration can take hours~\cite{xeg}. Other approaches block cycles incrementally~\cite{hansen}, maintain acyclicity in treewidth-based dynamic programming~\cite{sun}, or penalize cyclic dependencies in continuous relaxation~\cite{smoothe}. These approaches generally do not distinguish removable cycles from those encoding genuine extraction choices.

\textbf{Heuristic cycle removal.} Greedy tree extraction avoids cycles under positive costs but ignores sharing~\cite{egg,xeg}, while e-boost rejects cyclic candidates~\cite{eboost}. Tensat filters cyclic rewrites and breaks remaining cycles~\cite{tensat}. XEG constructs an acyclic search space around a greedy solution, eliminating acyclicity constraints in its ILP~\cite{xeg}. Similarly, CRISTAL removes cyclic choices in technology mapping~\cite{cristal}. Such restrictions improve efficiency but may exclude legal, potentially optimal extractions~\cite{smoothe,xeg}.

\textbf{Lossless simplification.} Extraction-gym removes e-nodes that depend on themselves, on the sole root, or on empty classes. It also removes unreachable classes~\cite{hansen}. Sun et~al.\ remove unreachable vertices and ``lone OR loops'' in their circuit representation~\cite[Sec.~4]{sun}. These rules identify specific unusable structures but do not fully characterize which e-nodes can participate in legal extractions.

This motivates a semantic analysis of cycles based on e-node participation in legal extractions rather than cyclic dependencies alone.

\subsection{Directed B-Hypergraphs}\label{sec:bg-hyper}

\textbf{Representing AND/OR dependencies.} The class dependency graph loses the AND/OR structure of an e-graph. A directed B-hypergraph~\cite{gallo} preserves this structure through hyperarcs $e=(T_e,h_e)$, each connecting a nonempty tail set $T_e$ to a single head $h_e\notin T_e$. For example, e-nodes $f(B,C)$ and $g(D)$ in class $A$ correspond to hyperarcs $\{B,C\}\to A$ and $\{D\}\to A$. Each tail represents an AND dependency, while alternative hyperarcs entering the same vertex represent an OR choice.

\textbf{B-connectivity and B-hyperpaths.} A hyperarc derives its head once all its tail vertices have been derived. The vertices \emph{B-connected} to a source $s$ form the least fixed point of this process~\cite{gallo}. An $s$--$d$ \emph{B-hyperpath} is an inclusion-minimal sub-hypergraph in which $d$ is B-connected to $s$~\cite[Def.~2]{pret}. Such a hyperpath is acyclic and derives each non-source vertex through exactly one hyperarc~\cite[Property~2]{pret}, matching the single-choice, dependency-closed, and acyclic requirements of DAG extraction. A virtual source supplies the leaf e-nodes.

\textbf{Hypernetworks.} A \emph{hypernetwork} is the union of hyperpaths~\cite{vol}. The $s$-hypernetwork $H_s$ contains all hyperpaths originating from $s$, while the $(s,d)$-hypernetwork $H_{s,d}$ contains all $s$--$d$ hyperpaths~\cite[Def.~3]{pret}. Although individual hyperpaths are acyclic, their union may contain cycles, capturing incompatible dependency choices across valid derivations.

Pretolani~\cite{pret} computes $H_s$ via head splitting and B-connectivity analysis, and $H_{s,d}$ in linear time on acyclic hypergraphs; computing the latter is NP-hard in general. Sec.~\ref{sec:hyper} establishes the correspondence between DAG extractions and B-hyperpaths, enabling these results to characterize dead e-nodes and removable cycles.

\section{Semantic Cycle Analysis}\label{sec:model}

Cycle removability is a property of the extraction space, not of the cycle topology alone. We first explain how cycles arise during saturation, then characterize which cycles can be removed without losing legal extractions, and finally reduce their identification to a hypernetwork problem.

\subsection{Extraction Semantics and Cycle Origins}\label{sec:semantics}

\textbf{Extraction semantics.} A finite e-graph is represented by
\[
G=(C,N,\owner,\ch),
\]
where $C$ is the set of e-classes and $N$ is the set of labelled e-nodes. Each e-node $n$ belongs to class $\owner(n)$ and has ordered child classes $\ch(n)$. We assume a designated root class $R$. Multiple outputs are represented by a fresh root with a single e-node whose children are all output classes.

For an e-node selection $S\subseteq N$, let $C_S=\{\owner(n):n\in S\}$ denote its used classes. When all children belong to $C_S$, its dependency graph $D_S$ has vertex set $C_S$ and an edge $\owner(n)\to B$ for every $n\in S$ and $B\in\ch(n)$.

\begin{formaldefinition}
\begin{definition}[Legal extraction]\label{def:extraction}
A selection $S\subseteq N$ is a \emph{legal extraction} for class $X$ if (i)~it selects exactly one e-node per used class; (ii)~all children of selected e-nodes belong to $C_S$; (iii)~$X\in C_S$ and every used class is reachable from $X$ in $D_S$; and (iv)~$D_S$ is acyclic. We denote the set of legal extractions for $X$ by $\Sol_X(G)$.
\end{definition}
\end{formaldefinition}

These conditions ensure that shared classes have a consistent implementation, all required dependencies are satisfied, and the extracted program is a rooted DAG.

\textbf{Potential dependencies and cycle origins.} Unlike an individual extraction, the \emph{class dependency graph} $D(G)$ contains an edge $A\to B$ whenever any e-node of $A$ uses $B$. It therefore represents potential rather than necessarily realizable dependencies. Throughout this paper, a cycle of an e-graph refers to a simple directed cycle in $D(G)$.

Under standard e-graph construction, adding a new e-node to a fresh class cannot create a cycle, as the new class has no incoming dependencies. Cycles instead arise through class merging: identifying the endpoints of a dependency path closes that path into a cycle. For example, $x\cdot1\to x$ merges a term with its child, producing a self-loop, while $\neg\neg x\to x$ merges a term with its grandchild, producing a nontrivial cycle. Multiple merges may also create mutual dependencies between classes representing different values. For instance, folding $2\cdot3$ into $6$ and $6\div3$ into $2$ can produce the cycle in Fig.~\ref{fig:cases}(c).

Although these cycles arise naturally from equality saturation, their presence alone does not reveal whether the corresponding dependencies can participate in legal extractions.

\subsection{From E-Node Liveness to Cycle Removability}\label{sec:kinds}

Rather than analyzing cycles directly, we first ask whether their supporting e-nodes can participate in legal extractions. An e-node may be intrinsically unrealizable, realizable only outside the designated root context, or realizable within a complete extraction.

\begin{formaldefinition}
\begin{definition}[E-node liveness]\label{def:dead}
Let $\Live(n\mid X)$ hold iff some $S\in\Sol_X(G)$ contains $n$. For an e-node $n$ belonging to class $A=\owner(n)$, we define:
\begin{itemize}
    \item \emph{Local-dead (LD):} $\neg\Live(n\mid A)$.
    \item \emph{Root-context-dead (RCD):} $\Live(n\mid A)\land\neg\Live(n\mid R)$.
    \item \emph{Root-live:} $\Live(n\mid R)$.
\end{itemize}
An e-node is \emph{local-live} if it is not LD.
\end{definition}
\end{formaldefinition}

LD describes intrinsic non-realizability, whereas RCD describes contextual non-realizability. As illustrated in Fig.~\ref{fig:cases}(a,b), an LD e-node cannot form a legal computation even in isolation, while an RCD e-node can form a legal computation but cannot participate in an extraction of $R$.

Every root-live e-node is necessarily local-live: restricting a legal extraction containing $n$ to the classes reachable from $\owner(n)$ yields a legal extraction rooted at $\owner(n)$ that still contains $n$. Consequently, LD e-nodes cannot occur in any legal extraction, and LD, RCD, and root-live partition $N$.

Let $G_1$ be the e-graph obtained by removing all LD e-nodes, and $G_2$ by additionally removing all RCD e-nodes. Neither operation removes a legal extraction of $R$:
\[
\boxed{
\Sol_R(G)=\Sol_R(G_1)=\Sol_R(G_2).
}
\]
Moreover, since every remaining e-node of $G_2$ belongs to some legal extraction, its dependency graph is exactly the union of all legal extraction DAGs:
\[
\begin{aligned}
D_\live &:= \bigcup_{S\in\Sol_R(G)}D_S\\
&=D(G_2)\subseteq D(G_1)\subseteq D(G),
\end{aligned}
\]
where inclusion is understood over edge sets. Thus, semantic pruning reduces the dependency graph without changing the legal extraction space.

\begin{formaldefinition}
\begin{definition}[Kinds of cycles]\label{def:cycles}
A cycle of $D(G)$ is:
\begin{itemize}
    \item \emph{LD-removable} if it disappears from $D(G_1)$;
    \item \emph{RCD-removable} if it remains in $D(G_1)$ but disappears from $D(G_2)$;
    \item \emph{Residual} if it remains in $D(G_2)=D_\live$.
\end{itemize}
An e-graph has \emph{topological choice freedom} (TCF) if it contains a residual cycle.
\end{definition}
\end{formaldefinition}

\begin{figure}[t]
\centering
\includegraphics{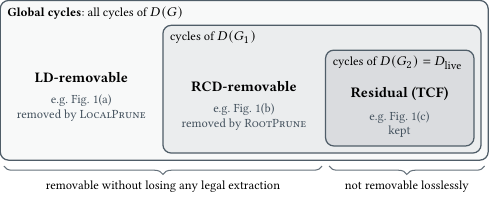}
\caption{Semantic classification of e-graph cycles. Removing LD and RCD e-nodes progressively eliminates removable cycles without changing the legal extraction space. Residual cycles encode genuine topological choices.}
\Description{Three nested rounded rectangles representing the cycles of the original, locally realizable, and root-live dependency graphs. The two outer bands represent LD-removable and RCD-removable cycles; the innermost rectangle represents residual cycles.}
\label{fig:kinds}
\end{figure}

Fig.~\ref{fig:kinds} summarizes this classification. Several e-nodes may support the same dependency edge: deleting one supporting e-node does not necessarily remove the edge or its cycles (Fig.~\ref{fig:hyper}(b,d)). We therefore classify cycles by the pruning stage at which they disappear, rather than by the presence of individual dead e-nodes.

Residual cycles are fundamentally different from removable ones. Every edge of a residual cycle occurs in at least one legal extraction, although no legal extraction contains the entire cycle. Such a cycle arises from combining individually acyclic but collectively incompatible dependency orders. TCF thus concerns the incompatibility of legal computation orders, rather than the number of available extractions or the recursive expansion of equivalent terms~\cite{suciu}.

\begin{formalresult}
\begin{theorem}[Lossless cycle removal]\label{thm:level}
The following statements are equivalent:
\begin{enumerate}
    \item $D(G_2)$ is acyclic.
    \item All legal extractions of $R$ admit a common topological order.
    \item There exists a sub-e-graph obtained solely by deleting e-nodes from $G$ whose dependency graph is acyclic and whose legal extractions are exactly $\Sol_R(G)$.
\end{enumerate}
\end{theorem}
\end{formalresult}

\begin{proof}
(i)$\Leftrightarrow$(ii): a common topological order of all legal extraction DAGs is exactly a topological order of their union $D_\live=D(G_2)$. (i)$\Rightarrow$(iii): $G_2$ is such a sub-e-graph. (iii)$\Rightarrow$(i): every sub-e-graph preserving all legal extractions must retain every root-live e-node, and its dependency graph must therefore contain $D(G_2)$. If $D(G_2)$ contains a cycle, so does any such sub-e-graph.
\end{proof}

Theorem~\ref{thm:level} establishes the boundary of lossless cycle removal. Removable cycles can be eliminated without affecting any legal extraction or its cost. Residual cycles, in contrast, cannot be broken through e-node deletion without sacrificing legal solutions. Consequently, an exact extractor operating on $G_2$ needs to enforce acyclicity only within its remaining cyclic SCCs.

\subsection{Characterizing Liveness via B-Hyperpaths}\label{sec:hyper}

The preceding classification precisely characterizes removable cycles, but leaves a computational question: how can we determine whether an e-node belongs to any legal extraction without enumerating the entire extraction space? We address this question using established B-hypergraph theory (Sec.~\ref{sec:bg-hyper}).

\textbf{From e-graphs to B-hypergraphs.} We construct a directed B-hypergraph $H(G)$ whose vertices are $C\cup\{s\}$, where $s$ is a fresh source representing the availability of leaf computations. Each non-self-dependent e-node $n\in A$ becomes a labelled hyperarc $e_n=(T_n,A)$, where
\[
T_n=
\begin{cases}
\{s\}, & \text{if }n\text{ is a leaf},\\
\{B:B\in\ch(n)\}, & \text{otherwise}.
\end{cases}
\]
Hyperarcs point from children to parent, following the order of computation rather than dependency. Their tails preserve the AND semantics of e-nodes, while alternative incoming hyperarcs preserve the OR semantics of e-classes.

\begin{figure*}[t]
\centering
\includegraphics{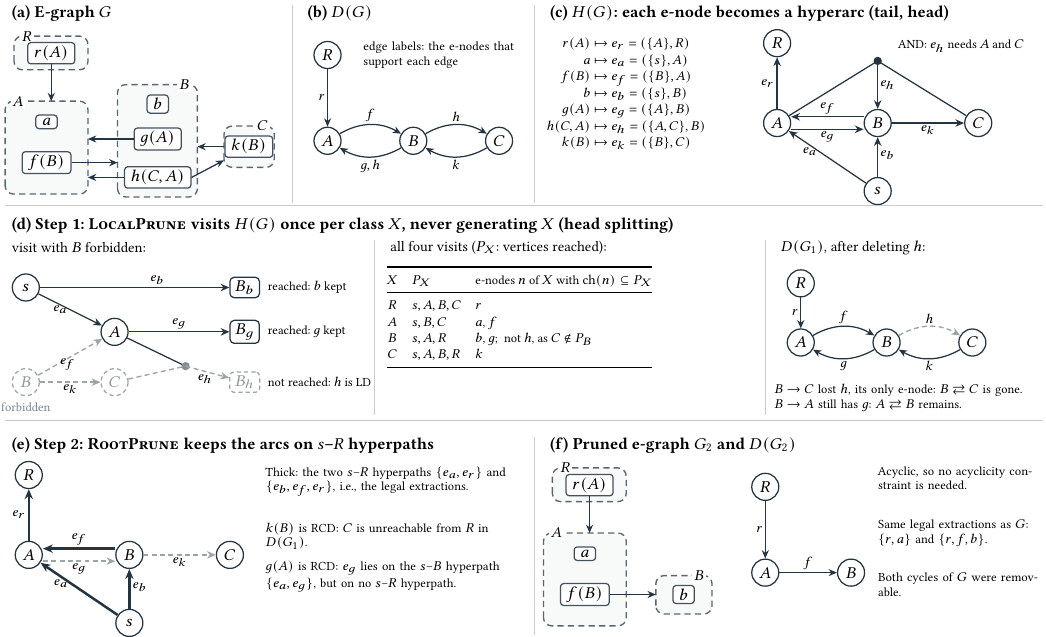}
\caption{Semantic cycle removal via B-hypergraphs. (a--c) An e-graph, its class dependency graph, and its B-hypergraph representation. (d) \textsc{LocalPrune} identifies $h(C,A)$ as LD, eliminating the cycle $B\rightleftarrows C$. (e) \textsc{RootPrune} identifies $g(A)$ and $k(B)$ as RCD, eliminating $A\rightleftarrows B$. (f) The resulting acyclic e-graph preserves all legal extractions.}
\Description{A figure in three rows. Row one: (a) an e-graph with dashed e-classes R, A, B, C and solid e-nodes r(A); a and f(B); b, g(A) and h(C,A); and k(B). (b) Its class dependency graph with edges R to A labelled r, A to B labelled f, B to A labelled g and h, B to C labelled h, and C to B labelled k. (c) A table mapping each e-node to a hyperarc, such as h(C,A) to the hyperarc from A and C to B, and a drawing of the B-hypergraph with source s. Row two: (d) the visit with B forbidden, where the arcs into B go to separate terminals; terminals for b and g are reached and the terminal for h is not, because C is never generated; a table of the four visits; and the dependency graph after deleting h, where the cycle between B and C is gone. Row three: (e) the hypergraph with the two hyperpaths from s to R drawn thick and the arcs of g and k dashed; (f) the pruned e-graph with r(A), a, f(B) and b, whose dependency graph R to A to B is acyclic.}
\label{fig:hyper}
\end{figure*}

Fig.~\ref{fig:hyper}(a--c) illustrates this transformation. Distinct e-nodes retain distinct hyperarc labels, even when their tails and heads coincide. Repeated children appear only once in a tail, but their original ordered arguments remain associated with the e-node. Directly self-dependent e-nodes are excluded from $H(G)$ because they are necessarily LD and B-hyperarcs cannot contain their head in their tail.

The key observation is that computing a root class through a legal extraction is equivalent to deriving a destination through an inclusion-minimal set of hyperarcs.

\begin{formalresult}
\begin{theorem}[Extraction--hyperpath correspondence]\label{thm:hyperpath}
The mapping
\[
S\mapsto\{e_n:n\in S\}
\]
establishes a bijection between the legal extractions $\Sol_R(G)$ and the $s$--$R$ B-hyperpaths of $H(G)$.
\end{theorem}
\end{formalresult}

\begin{proof}
\emph{Extraction to hyperpath.} Given a legal extraction, firing its corresponding hyperarcs in reverse topological order of $D_S$ derives $R$ from $s$. Every used class has exactly one generating hyperarc and contributes to the computation of $R$. Removing any hyperarc therefore prevents its head from being derived and propagates this failure along its dependencies toward $R$, establishing minimality.

\emph{Hyperpath to extraction.} Take a B-hyperpath that derives $R$ and record the first hyperarc that derives each vertex. Tracing these derivations backward from $R$ yields a dependency-closed selection with exactly one generating hyperarc per required class. Since every recorded hyperarc depends only on previously derived vertices, the selection is acyclic. Minimality of the hyperpath ensures that no hyperarc lies outside this selection. Reading the hyperarc labels thus recovers a legal extraction. Both constructions preserve e-node identities and are inverse to one another.
\end{proof}

\textbf{From hyperpaths to semantic liveness.} While an individual B-hyperpath represents one legal extraction, the union of B-hyperpaths identifies every e-node that can participate in a legal extraction. This is precisely the notion of a hypernetwork introduced by Volpentesta~\cite{vol} and studied algorithmically by Pretolani~\cite{pret}.

The source hypernetwork $H_s$ captures all realizable computations, regardless of their destination, whereas the source-to-root hypernetwork $H_{s,R}$ captures only computations that contribute to legal extractions of $R$. Their difference therefore characterizes the distinction between local and root-context realizability.

\begin{formalresult}
\begin{corollary}[Semantic liveness via hypernetworks]\label{cor:dead}
For every non-self-dependent e-node $n$,
\[
\begin{aligned}
n\text{ is local-live}
&\iff e_n\in E(H_s),\\
n\text{ is root-live}
&\iff e_n\in E(H_{s,R}).
\end{aligned}
\]
Consequently, among non-self-dependent e-nodes,
\[
\begin{aligned}
\mathrm{LD}
&\longleftrightarrow E(H(G))\setminus E(H_s),\\
\mathrm{RCD}
&\longleftrightarrow E(H_s)\setminus E(H_{s,R}).
\end{aligned}
\]
\end{corollary}
\end{formalresult}

\begin{proof}
Root-liveness follows directly from Theorem~\ref{thm:hyperpath}. For local-liveness, an extraction rooted at $\owner(n)$ gives a hyperpath containing $e_n$. Conversely, any hyperpath containing $e_n$ corresponds to a legal extraction whose sub-extraction rooted at $\owner(n)$ witnesses the local realizability of $n$. The two dead-node characterizations follow immediately.
\end{proof}

This reduction transforms semantic cycle analysis into two established hypernetwork problems. Computing $H_s$ eliminates intrinsically unrealizable structures, while computing $H_{s,R}$ eliminates structures that cannot participate in a legal extraction of the designated root. Directly self-dependent e-nodes are removed separately as LD. The next section adapts existing hypernetwork algorithms~\cite{vol,pret} to perform these two pruning stages.

\section{Removing Cycles with Hypernetwork Algorithms}\label{sec:alg}

The correspondence established in Sec.~\ref{sec:hyper} allows us to identify removable cycles without explicitly enumerating them. Instead, we compute two hypernetworks using established algorithms~\cite{vol,pret}: the source hypernetwork $H_s$ for local realizability, and the source-to-root hypernetwork $H_{s,R}$ for root-context realizability. Alg.~\ref{alg:prune} summarizes the resulting pruning procedure. Let $L=|C|+|N|+\sum_n|\ch(n)|$ denote the input size, and let $G[K]$ retain exactly the e-nodes in $K$.

\textbf{B-connectivity.} Both pruning stages rely on $\textsc{Visit}(H,F)$, a standard linear-time B-visit~\cite{gallo} that computes the vertices B-connected to $s$ while preventing class $F$ from being generated. Setting $F=\bot$ forbids nothing. Each hyperarc maintains a counter of its unvisited tail vertices and fires when the counter reaches zero. Since each vertex and tail incidence is processed once, a visit takes $O(L)$ time. The classes reached without a forbidden class are precisely the \emph{productive} classes, i.e., those admitting a legal extraction.

\subsection{Removing Local-Dead E-Nodes}

An e-node $n\in A$ is locally realizable only if all its children can be computed without using $A$ again. Otherwise, selecting $n$ necessarily introduces a cyclic dependency or an unrealizable child.

\begin{formalresult}
\begin{proposition}[Local realizability]\label{prop:local}
Let $P_A=\textsc{Visit}(H(G),A)$. An e-node $n\in A$ is local-live if and only if
\[
\ch(n)\subseteq P_A.
\]
\end{proposition}
\end{formalresult}

\begin{proof}
If a legal extraction rooted at $A$ selects $n$, its descendants cannot depend on $A$, and hence every child of $n$ belongs to $P_A$. Conversely, if every child belongs to $P_A$, selecting the hyperarc that first generates each required class yields an acyclic and consistent computation of all children without using $A$. Adding $n$ therefore gives a legal extraction rooted at $A$.
\end{proof}

\textsc{LocalPrune} implements Pretolani's head-splitting test~\cite[Sec.~3.1, Lemma~1]{pret}. Rather than explicitly redirecting each incoming hyperarc of $A$ to a separate terminal, we equivalently forbid $A$ during a B-visit and test all its e-nodes against the resulting set $P_A$. Fig.~\ref{fig:hyper}(d) illustrates this operation: forbidding $B$ prevents $C$ from being generated, identifying $h(C,A)$ as LD. Removing all LD e-nodes yields $G_1$.

\subsection{Removing Root-Context-Dead E-Nodes}

\begin{algorithm}[t]
\caption{Lossless semantic pruning}\label{alg:prune}
\small
\begin{algorithmic}[1]
\Function{LocalPrune}{$G$}
    \State $H\gets H(G)$
    \State $P\gets\Call{Visit}{H,\bot}$
    \State $K\gets\emptyset$
    \For{each class $A\in P\setminus\{s\}$}
        \State $P_A\gets\Call{Visit}{H,A}$
        \State $K\gets K\cup\{n\in A:\ch(n)\subseteq P_A\}$
    \EndFor
    \State \Return $G[K]$
\EndFunction
\Function{RootPrune}{$G_1,R$}
    \If{$D(G_1)$ is cyclic}
        \State \Return \Call{WitnessSearch}{$G_1,R$}
    \EndIf
    \State $P\gets\Call{Visit}{H(G_1),\bot}$
    \If{$R\notin P$}
        \State \Return $G_1[\emptyset]$
    \EndIf
    \State $K\gets\{n\in N(G_1):\ch(n)\subseteq P\}$
    \State $U\gets\Call{Reachable}{D(G_1[K]),R}$
    \State \Return $G_1[\{n\in K:\owner(n)\in U\}]$
\EndFunction
\end{algorithmic}
\end{algorithm}

Local realizability does not guarantee that an e-node can participate in an extraction of the designated root. To identify these additional dead e-nodes, \textsc{RootPrune} computes the source-to-root hypernetwork of $G_1$.

\textbf{Acyclic case.} If $D(G_1)$ is acyclic, we apply Pretolani's linear-time algorithm~\cite[Sec.~4.1, Thm.~2]{pret}. We first retain e-nodes whose children are productive, then retain only those whose owning classes are reachable from $R$. Acyclicity guarantees that such an e-node can be embedded in a legal root extraction: a path from $R$ to its class can be completed using productive alternatives without introducing a cycle.

\textbf{Cyclic case.} Computing the source-to-root hypernetwork is NP-hard in general~\cite{pret}. We therefore use a witness-based procedure that combines inexpensive liveness certification with exact solving. For any total order $\pi$ of the classes, retaining only e-nodes whose dependencies respect $\pi$ produces an acyclic sub-e-graph. Applying the acyclic algorithm to this subgraph certifies a subset of root-live e-nodes. We sample such orders within SCCs and use an exact constraint solver for the remaining unclassified e-nodes. Each feasible, root-reachable extraction certifies its selected e-nodes as live, while an infeasibility proof for a query requiring at least one unclassified e-node certifies that none of the queried e-nodes is root-live.

Sampling alone is not sufficient for exact pruning: an unclassified e-node is removed only after its non-realizability has been established. Alternatively, enumerating all internal orders of every SCC provides an exact reference procedure for small inputs.

After all e-nodes are classified, removing the RCD e-nodes yields $G_2$, whose remaining cycles are precisely the residual cycles defined in Sec.~\ref{sec:kinds}.

\subsection{Complexity}

\textsc{LocalPrune} performs one $O(L)$ B-visit per productive class, requiring $O(|C|L)$ time and $O(L)$ auxiliary space. The visits can be localized to SCCs because dependencies outside the SCC of the forbidden class cannot return to it. Treating productive downstream classes as boundary conditions reduces the complexity to $O(L+\sum_i s_iL_i)$, where $s_i$ and $L_i$ denote the class count and incidence size of SCC $i$.

\textsc{RootPrune} takes $O(L)$ time when $D(G_1)$ is acyclic. Otherwise, each sampled order requires $O(L)$ time, while exact liveness queries may require exponential time. Exhaustively enumerating all SCC-internal order combinations takes $O(L\prod_i s_i!)$ time in the worst case.

\section{Experiments}\label{sec:exp}

Our evaluation addresses four research questions: \textbf{Q1:} Does semantic pruning preserve every legal extraction? \textbf{Q2:} Where do cycles in real e-graphs come from, and how many are removable? \textbf{Q3:} How does lossless pruning affect exact extraction? \textbf{Q4:} What is lost when cycles are broken heuristically?

\textbf{Benchmarks.} We evaluate two sets of e-graphs. The \SmallGraphCount{} \emph{small e-graphs} include five motivating cases (Fig.~\ref{fig:cases}, an AND-dependency gadget, and a diamond with a shared class), \FamilyGraphCount{} parametric instances that scale these structures, \RewriteCount{} e-graphs saturated from twelve arithmetic programs, and \RandomCount{} seeded random AND-OR e-graphs with 2--8 classes. The arithmetic programs use constant folding, cancellation, identities, and double negation, with and without commutativity. The \emph{real e-graphs} comprise all \BenchTotal{} instances used in the XEG evaluation~\cite{xeg}, spanning nine benchmark suites and \BenchNodes{} e-nodes, including synthetic roots. Of these, \BenchCyclic{} contain cycles. All real instances have integer-valued e-node costs.

\textbf{Implementation and validation.} We implement Alg.~\ref{alg:prune} in Python. Two independent exhaustive oracles validate the small instances: one enumerates choice functions, while the other backtracks from $R$. Neither shares code with the pruning implementation. For cyclic root-context analysis, \textsc{WitnessSearch} samples breadth-first and up to 64 random orders within each SCC, with a 600\,s budget per instance. On the extraction-solving subset it uses CP-SAT to query any e-nodes the orders leave unclassified. The 11 partly classified instances are rerun with 256 orders and up to 3{,}600\,s. We follow up on Tensat \texttt{nasrnn} by contracting e-classes with a single remaining e-node, except for the designated root. For each remaining alternative we replace its forced descendants with the set of branching classes they require. This preserves cycle feasibility: a cycle of selected dependencies either projects to a cycle between the retained classes or would have consisted entirely of forced classes, which local pruning excludes. We sample 256 productive orders in the contracted graph and query SAT for any remaining uncertified alternative. Unclassified e-nodes are conservatively retained.

\textbf{Extraction setup.} Exact DAG extraction uses CP-SAT from Google OR-Tools~9.12, following the formulation in Sec.~\ref{sec:bg-cycles}. Order constraints are conditioned on e-node selection and restricted to edges inside cyclic SCCs. Every returned extraction and CP-SAT liveness witness is independently verified. Explicit witnesses reconstructed from sampled orders are audited on a sample of up to 20 e-nodes per graph. Experiments run on a shared Intel Xeon Platinum 8358P server. We use six solver workers and a 120\,s extraction timeout. The one-minute system load average was approximately \XUptime{} at the start of the extraction study. Runtime comparisons are therefore indicative rather than controlled performance measurements.

\subsection{Q1: Pruning Preserves Every Legal Extraction}

\textbf{Exhaustive validation.} On all small e-graphs, the complete sets of legal extractions before and after pruning are identical:
\[
\Sol_R(G)=\Sol_R(G_1)=\Sol_R(G_2).
\]
Both independent oracles confirm that $G_1$ retains exactly the locally realizable e-nodes and $G_2$ exactly the root-live e-nodes (Table~\ref{tab:small}). Optimal costs agree across all three stages under a random non-negative cost assignment per graph. For instances with at most ten hyperarcs, exhaustive enumeration of inclusion-minimal B-hyperpaths reproduces the legal extractions, independently validating Theorem~\ref{thm:hyperpath}.

\textbf{Cycles generated by saturation.} Our saturation engine reproduces all three cycle types in Fig.~\ref{fig:cases}: the outputs $y\cdot3$ and $(y\cdot3)\div3$ produce the LD case, $(6\div3)\cdot3$ produces the RCD case, and $2\cdot3$ together with $6\div3$ produces the residual case. These examples demonstrate that the three categories arise naturally through equality saturation rather than only in manually constructed e-graphs.

\textbf{Validation on real e-graphs.} Where proven XEG ILP optima~\cite{xeg} are available for comparison, the objectives agree except for the initial run on E-Syn \texttt{i7}. This instance also accounts for the only objective discrepancy between $G$ and $G_1$ when both runs report optimality. CP-SAT first reported an optimum of 1898 on $G$, but found 1897 on $G_1$, matching XEG. The latter extraction is independently verified as legal in $G$, and three additional runs on $G$ with different seeds all report 1897 as optimal. The verified cost of 1897 on $G$ rules out 1898 as its optimum.

\begin{table}[t]
\caption{Exhaustive validation on small e-graphs, aggregated by family. Cyclic SCCs are strongly connected components containing at least one cycle. DAGs denotes the number of legal extractions, which remains identical across all three pruning stages.}
\label{tab:small}
\centering\scriptsize\setlength{\tabcolsep}{2pt}
\begin{tabular}{@{}llrrrrrrrrr@{}}
\toprule
& & & & \multicolumn{3}{c}{E-nodes} & \multicolumn{3}{c}{Cyclic SCCs} & \\
\cmidrule(lr){5-7}\cmidrule(lr){8-10}
Family & Size & \#G & $|N|$ & LD & RCD & Live & $G$ & $G_1$ & $G_2$ & DAGs\\
\midrule
Motivating & -- & 5 & 25 & 2 & 1 & 22 & 4 & 2 & 1 & 10 \\
\midrule
LD rings & $\ell{=}2$--6 & 5 & 30 & 5 & 0 & 25 & 5 & 0 & 0 & 5 \\
RCD rings & $\ell{=}2$--6 & 5 & 45 & 0 & 5 & 40 & 5 & 5 & 0 & 20 \\
TCF rings & $\ell{=}2$--6 & 5 & 45 & 0 & 0 & 45 & 5 & 5 & 5 & 119 \\
Indep.\ pairs & $k{=}1$--5 & 5 & 65 & 0 & 0 & 65 & 15 & 15 & 15 & 363 \\
AND width & $w{=}1$--5 & 5 & 40 & 5 & 0 & 35 & 5 & 0 & 0 & 31 \\
DAG ladders & $d{=}1$--5 & 5 & 45 & 0 & 0 & 45 & 0 & 0 & 0 & 124 \\
Mixed rings & $\ell{=}2$--4 & 3 & 51 & 3 & 3 & 45 & 9 & 6 & 3 & 87 \\
\midrule
Rewrite-generated & 12 programs & 24 & 170 & 29 & 28 & 113 & 28 & 12 & 8 & 80 \\
Random & seeds 0--999 & 1{,}000 & 9{,}836 & 3{,}156 & 3{,}739 & 2{,}941 & 1{,}488 & 242 & 14 & 2{,}145 \\
\midrule
Total & -- & 1{,}062 & 10{,}352 & 3{,}200 & 3{,}776 & 3{,}376 & 1{,}564 & 287 & 46 & 2{,}984 \\
\bottomrule
\end{tabular}
\end{table}

\begin{table*}[t]
\caption{Semantic cycle analysis of the \BenchTotal{} real e-graphs from XEG~\cite{xeg}, grouped by benchmark suite and sorted by size. LD and RCD denote the e-nodes removed by \textsc{LocalPrune} and \textsc{RootPrune}, respectively; Red.\% is their combined removal percentage. The $D(G)$, $D(G_1)$, and $D(G_2)$ columns count the e-classes on cycles before and after each pruning stage. The Acyc. column uses \checkmark{} for lossless acyclicization, $\times$ for a certified residual cycle, and -- for an originally acyclic e-graph. Total rows report acyclic after pruning / originally cyclic.}
\label{tab:full}
\centering\scriptsize\setlength{\tabcolsep}{2.2pt}
\begin{tabular}[t]{@{}lrrrrrrrc@{}}
\toprule
& & \multicolumn{3}{c}{E-nodes removed} & \multicolumn{3}{c}{Classes on cycles} & \\
\cmidrule(lr){3-5}\cmidrule(lr){6-8}
E-graph & \#e-nodes & LD & RCD & Red.\,\% & $D(G)$ & $D(G_1)$ & $D(G_2)$ & Acyc.\\
\midrule
\multicolumn{9}{@{}l}{\textbf{BoolE}~\cite{boole}: Boolean reasoning and logic synthesis} \\
mul16 & 10{,}509 & 0 & 0 & 0.0 & 3{,}620 & 3{,}620 & 3{,}620 & $\times$ \\
mul16map & 17{,}201 & 2{,}623 & 107 & 15.9 & 5{,}246 & 0 & 0 & \checkmark \\
mul32 & 44{,}557 & 0 & 0 & 0.0 & 15{,}428 & 15{,}428 & 15{,}428 & $\times$ \\
mul32map & 73{,}442 & 11{,}433 & 444 & 16.2 & 22{,}866 & 0 & 0 & \checkmark \\
mul48 & 102{,}157 & 0 & 0 & 0.0 & 35{,}428 & 35{,}428 & 35{,}428 & $\times$ \\
mul48map & 168{,}940 & 26{,}515 & 1{,}030 & 16.3 & 53{,}030 & 0 & 0 & \checkmark \\
mul64 & 183{,}309 & 0 & 0 & 0.0 & 63{,}620 & 63{,}620 & 63{,}620 & $\times$ \\
mul80 & 288{,}013 & 0 & 0 & 0.0 & 100{,}004 & 100{,}004 & 100{,}004 & $\times$ \\
mul64map & 303{,}327 & 47{,}752 & 1{,}896 & 16.4 & 95{,}504 & 0 & 0 & \checkmark \\
mul96 & 416{,}269 & 0 & 0 & 0.0 & 144{,}580 & 144{,}580 & 144{,}580 & $\times$ \\
mul80map & 474{,}818 & 74{,}767 & 3{,}013 & 16.4 & 149{,}534 & 0 & 0 & \checkmark \\
mul112 & 568{,}077 & 0 & 0 & 0.0 & 197{,}348 & 197{,}348 & 197{,}348 & $\times$ \\
mul96map & 683{,}229 & 107{,}561 & 4{,}382 & 16.4 & 215{,}122 & 0 & 0 & \checkmark \\
mul128 & 743{,}437 & 0 & 0 & 0.0 & 258{,}308 & 258{,}308 & 258{,}308 & $\times$ \\
mul112map & 928{,}622 & 146{,}149 & 6{,}013 & 16.4 & 292{,}298 & 0 & 0 & \checkmark \\
mul128map & 1{,}212{,}206 & 190{,}715 & 7{,}902 & 16.4 & 381{,}430 & 0 & 0 & \checkmark \\
\cmidrule(l){2-9}
\textit{Total} & 6{,}218{,}113 & 607{,}515 & 24{,}787 & 10.2 & 2{,}033{,}366 & 818{,}336 & 818{,}336 & 8/16 \\
\midrule
\multicolumn{9}{@{}l}{\textbf{E-Syn}~\cite{esyn}: logic synthesis} \\
mul3 & 8{,}544 & 239 & 79 & 3.7 & 2{,}357 & 1{,}517 & 1{,}505 & $\times$ \\
c7552 & 9{,}988 & 3 & 155 & 1.6 & 1{,}255 & 1{,}254 & 948 & $\times$ \\
b12 & 10{,}987 & 331 & 253 & 5.3 & 1{,}782 & 1{,}271 & 1{,}051 & $\times$ \\
i7 & 11{,}241 & 245 & 101 & 3.1 & 645 & 434 & 368 & $\times$ \\
C432 & 11{,}695 & 732 & 492 & 10.5 & 1{,}894 & 1{,}437 & 1{,}419 & $\times$ \\
c2670 & 13{,}205 & 800 & 753 & 11.8 & 2{,}439 & 1{,}599 & 1{,}407 & $\times$ \\
C5315 & 13{,}774 & 339 & 312 & 4.7 & 1{,}006 & 731 & 641 & $\times$ \\
mul5 & 13{,}967 & 115 & 11 & 0.9 & 4{,}875 & 752 & 734 & $\times$ \\
qdiv & 14{,}604 & 48 & 250 & 2.0 & 1{,}750 & 1{,}702 & 1{,}404 & $\times$ \\
max & 17{,}503 & 0 & 142 & 0.8 & 1{,}480 & 1{,}480 & 1{,}200 & $\times$ \\
bar & 19{,}068 & 0 & 130 & 0.7 & 512 & 512 & 256 & $\times$ \\
cavlc & 23{,}728 & 10 & 10 & 0.1 & 1{,}446 & 1{,}426 & 1{,}410 & $\times$ \\
adder & 29{,}701 & 256 & 5 & 0.9 & 4{,}596 & 4{,}084 & 4{,}078 & $\times$ \\
frg2 & 32{,}022 & 120 & 61 & 0.6 & 3{,}006 & 2{,}766 & 2{,}648 & $\times$ \\
\cmidrule(l){2-9}
\textit{Total} & 230{,}027 & 3{,}238 & 2{,}754 & 2.6 & 29{,}043 & 20{,}965 & 19{,}069 & 0/14 \\
\midrule
\multicolumn{9}{@{}l}{\textbf{E-morphic}~\cite{emorphic}: logic synthesis} \\
sin & 20{,}390 & 3 & 69 & 0.4 & 2{,}739 & 2{,}735 & 2{,}621 & $\times$ \\
arbiter & 36{,}257 & 0 & 127 & 0.4 & 512 & 512 & 262 & $\times$ \\
square & 88{,}865 & 0 & 1 & 0.0 & 0 & 0 & 0 & -- \\
multiplier & 94{,}459 & 0 & 2 & 0.0 & 0 & 0 & 0 & -- \\
log2 & 142{,}619 & 3 & 4 & 0.0 & 6 & 3 & 3 & $\times$ \\
mem\_ctrl & 165{,}084 & 0 & 1 & 0.0 & 0 & 0 & 0 & -- \\
div & 190{,}310 & 0 & 2 & 0.0 & 0 & 0 & 0 & -- \\
\cmidrule(l){2-9}
\textit{Total} & 737{,}984 & 6 & 206 & 0.0 & 3{,}257 & 3{,}250 & 2{,}886 & 0/3 \\
\midrule
\multicolumn{9}{@{}l}{\textbf{IMpress}~\cite{impress}: FPGA high-level synthesis} \\
mul512 & 10{,}275 & 0 & 0 & 0.0 & 0 & 0 & 0 & -- \\
mul1024 & 51{,}648 & 0 & 0 & 0.0 & 0 & 0 & 0 & -- \\
mul2048 & 102{,}030 & 0 & 0 & 0.0 & 0 & 0 & 0 & -- \\
\cmidrule(l){2-9}
\textit{Total} & 163{,}953 & 0 & 0 & 0.0 & 0 & 0 & 0 & -- \\
\midrule
\multicolumn{9}{@{}l}{\textbf{Tensat}~\cite{tensat}: tensor graph optimization} \\
vgg & 2{,}726 & 90 & $\geq$108 & $\geq$7.2 & 1{,}171 & 1{,}078 & $\leq$1{,}068 & $\times$ \\
resnet50 & 4{,}350 & 212 & 452 & 15.3 & 2{,}474 & 1{,}846 & 0 & \checkmark \\
bert & 20{,}244 & 0 & 0 & 0.0 & 2{,}534 & 2{,}534 & 2{,}534 & $\times$ \\
nasneta & 43{,}072 & 0 & 0 & 0.0 & 60 & 60 & 60 & $\times$ \\
nasrnn & 57{,}800 & 600 & 3{,}120 & 6.4 & 19{,}882 & 17{,}178 & 0 & \checkmark \\
\cmidrule(l){2-9}
\textit{Total} & 128{,}192 & 902 & $\geq$3{,}680 & $\geq$3.5 & 26{,}121 & 22{,}696 & $\leq$3{,}662 & 2/5 \\
\bottomrule
\end{tabular}\hfill
\begin{tabular}[t]{@{}lrrrrrrrc@{}}
\toprule
& & \multicolumn{3}{c}{E-nodes removed} & \multicolumn{3}{c}{Classes on cycles} & \\
\cmidrule(lr){3-5}\cmidrule(lr){6-8}
E-graph & \#e-nodes & LD & RCD & Red.\,\% & $D(G)$ & $D(G_1)$ & $D(G_2)$ & Acyc.\\
\midrule
\multicolumn{9}{@{}l}{\textbf{FlexC}~\cite{flexc}: CGRA mapping} \\
flexc\_03 & 6{,}769 & 2{,}685 & 3{,}591 & 92.7 & 1{,}587 & 470 & 2 & $\times$ \\
flexc\_4a & 6{,}769 & 2{,}685 & 3{,}591 & 92.7 & 1{,}587 & 470 & 2 & $\times$ \\
flexc\_67 & 6{,}769 & 2{,}685 & 3{,}591 & 92.7 & 1{,}587 & 470 & 2 & $\times$ \\
flexc\_75 & 6{,}769 & 2{,}685 & 3{,}591 & 92.7 & 1{,}587 & 470 & 2 & $\times$ \\
flexc\_86 & 6{,}769 & 2{,}685 & 3{,}591 & 92.7 & 1{,}587 & 470 & 2 & $\times$ \\
flexc\_db & 6{,}769 & 2{,}685 & 3{,}591 & 92.7 & 1{,}587 & 470 & 2 & $\times$ \\
flexc\_7b & 11{,}780 & 4{,}663 & 5{,}799 & 88.8 & 2{,}368 & 653 & 2 & $\times$ \\
flexc\_5c & 12{,}424 & 4{,}976 & 4{,}599 & 77.1 & 2{,}520 & 913 & 14 & $\times$ \\
flexc\_85 & 12{,}424 & 4{,}976 & 4{,}599 & 77.1 & 2{,}520 & 913 & 14 & $\times$ \\
flexc\_a0 & 12{,}424 & 4{,}976 & 4{,}599 & 77.1 & 2{,}520 & 913 & 14 & $\times$ \\
flexc\_b8 & 12{,}424 & 4{,}976 & 4{,}599 & 77.1 & 2{,}520 & 913 & 14 & $\times$ \\
flexc\_ff & 12{,}424 & 4{,}976 & 4{,}599 & 77.1 & 2{,}520 & 913 & 14 & $\times$ \\
flexc\_fd & 12{,}459 & 5{,}027 & 5{,}729 & 86.3 & 1{,}935 & 623 & 6 & $\times$ \\
flexc\_fe & 19{,}831 & 8{,}078 & 10{,}709 & 94.7 & 4{,}433 & 1{,}157 & 2 & $\times$ \\
\cmidrule(l){2-9}
\textit{Total} & 146{,}804 & 58{,}758 & 66{,}778 & 85.5 & 30{,}858 & 9{,}818 & 92 & 0/14 \\
\midrule
\multicolumn{9}{@{}l}{\textbf{Rover}~\cite{rover}: datapath synthesis} \\
box5r & 1{,}838 & 606 & 210 & 44.4 & 6 & 0 & 0 & \checkmark \\
box3r & 2{,}369 & 128 & 30 & 6.7 & 49 & 0 & 0 & \checkmark \\
fir8t5r & 5{,}289 & 0 & 0 & 0.0 & 0 & 0 & 0 & -- \\
fir8t6r & 8{,}837 & 0 & 0 & 0.0 & 0 & 0 & 0 & -- \\
fir8t7r & 12{,}224 & 0 & 0 & 0.0 & 0 & 0 & 0 & -- \\
box4r & 12{,}537 & 1{,}187 & 651 & 14.7 & 664 & 130 & 130 & $\times$ \\
fir8t8r & 13{,}037 & 0 & 0 & 0.0 & 0 & 0 & 0 & -- \\
mcm378r & 16{,}206 & 2{,}354 & 594 & 18.2 & 2{,}301 & 1{,}415 & 1{,}414 & $\times$ \\
mcm379r & 16{,}960 & 2{,}412 & 788 & 18.9 & 2{,}626 & 1{,}626 & 1{,}625 & $\times$ \\
\cmidrule(l){2-9}
\textit{Total} & 89{,}297 & 6{,}687 & 2{,}273 & 10.0 & 5{,}646 & 3{,}171 & 3{,}169 & 2/5 \\
\midrule
\multicolumn{9}{@{}l}{\textbf{Diospyros}~\cite{diospyros}: DSP vectorization} \\
vaddr7 & 91 & 0 & 0 & 0.0 & 4 & 4 & 4 & $\times$ \\
vmjmzr14 & 369 & 0 & 0 & 0.0 & 4 & 4 & 4 & $\times$ \\
vpmr23 & 525 & 0 & 0 & 0.0 & 4 & 4 & 4 & $\times$ \\
vvamr23 & 525 & 0 & 0 & 0.0 & 4 & 4 & 4 & $\times$ \\
vmacr21 & 2{,}312 & 0 & 0 & 0.0 & 4 & 4 & 4 & $\times$ \\
vmm22r21 & 3{,}142 & 0 & 0 & 0.0 & 4 & 4 & 4 & $\times$ \\
specr26 & 3{,}172 & 0 & 0 & 0.0 & 4 & 4 & 4 & $\times$ \\
vmm22r26 & 3{,}172 & 0 & 0 & 0.0 & 4 & 4 & 4 & $\times$ \\
vcv22r36 & 3{,}764 & 0 & 0 & 0.0 & 4 & 4 & 4 & $\times$ \\
vmm23r58 & 15{,}384 & 0 & 0 & 0.0 & 4 & 4 & 4 & $\times$ \\
vcv33r168 & 144{,}861 & 0 & 0 & 0.0 & 4 & 4 & 4 & $\times$ \\
drcr2r18 & 154{,}773 & 0 & 0 & 0.0 & 546 & 546 & 546 & $\times$ \\
drcr18 & 218{,}933 & 0 & 0 & 0.0 & 546 & 546 & 546 & $\times$ \\
\cmidrule(l){2-9}
\textit{Total} & 551{,}023 & 0 & 0 & 0.0 & 1{,}136 & 1{,}136 & 1{,}136 & 0/13 \\
\midrule
\multicolumn{9}{@{}l}{\textbf{MaxSAT}~\cite{smoothe}: maximum satisfiability} \\
maxcut1 & 1{,}541 & 0 & 0 & 0.0 & 0 & 0 & 0 & -- \\
maxcut39 & 1{,}541 & 0 & 0 & 0.0 & 0 & 0 & 0 & -- \\
s2v1 & 2{,}881 & 0 & 0 & 0.0 & 0 & 0 & 0 & -- \\
s2v3 & 2{,}881 & 0 & 0 & 0.0 & 0 & 0 & 0 & -- \\
hamming6 & 3{,}777 & 0 & 0 & 0.0 & 0 & 0 & 0 & -- \\
johnson8 & 3{,}851 & 0 & 0 & 0.0 & 0 & 0 & 0 & -- \\
\cmidrule(l){2-9}
\textit{Total} & 16{,}472 & 0 & 0 & 0.0 & 0 & 0 & 0 & -- \\
\midrule
\textit{All 87} & 8{,}281{,}865 & 677{,}106 & $\geq$100{,}478 & $\geq$9.3 & 2{,}129{,}427 & 879{,}372 & $\leq$848{,}350 & 12/70 \\
\bottomrule
\end{tabular}
\end{table*}

\begin{figure*}[t]
\centering
\includegraphics{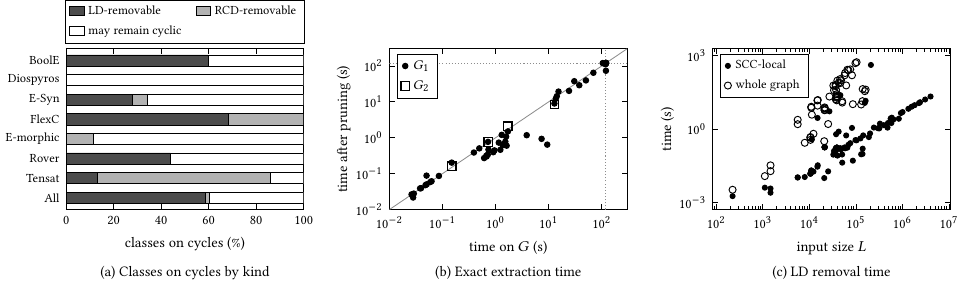}
\caption{Experimental overview. (a) Shares of the originally cyclic e-classes by pruning outcome. (b) Exact extraction time before and after pruning. The diagonal indicates equal time. Runs without an optimal solver status are plotted at the 120\,s limit (dotted lines). (c) Runtime of exact LD removal versus input size $L$. Whole-graph points show completed runs.}
\Description{Three plots. Left: horizontal stacked bars per suite showing the shares removable by LD or RCD pruning and the share that may remain cyclic. Middle: log-log scatter of solve time on the original e-graph against the pruned e-graph, with the diagonal and the time limit. Right: log-log scatter of LD removal time against input size for the SCC-local and the whole-graph variants.}
\label{fig:exp}
\end{figure*}

\subsection{Q2: Origins and Removability of Cycles}

\textbf{Where do cycles come from?} The dead structures observed in real e-graphs are consistent with the merge patterns discussed in Sec.~\ref{sec:semantics}. LD e-nodes account for \BenchLDPercent\% of all e-nodes and occur in \BenchCycWithLD{} of the \BenchCyclic{} cyclic instances. Among them, \BenchLDPairPercent\% correspond to inverse pairs, \BenchLDSelfPercent\% to self-loops, and \BenchLDOtherPercent\% to longer cycles. An inverse pair occurs when an e-node uses a child class whose every alternative depends on the owning class, as in $\neg\neg x$.

These patterns vary across applications. All LD e-nodes in BoolE are double negations, while most LD e-nodes in E-Syn, FlexC, and Rover are self-loops. In Tensat, LD structures arise from selecting the first component of a split whose input concatenates the owning class.

Importantly, similar rewrite patterns can also produce residual cycles. In BoolE multipliers without technology mapping, every residual SCC contains two classes. In the inspected cases, $X\ni\neg Y$ and $Y\ni\neg X$ form a mutual dependency, but both classes also contain an AND or OR alternative. Either class can therefore be computed from the other, reproducing the genuine topological choice illustrated in Fig.~\ref{fig:cases}(c). The presence of a double-negation cycle alone does not determine whether it is removable.

\textbf{How many cycles are removable?} Table~\ref{tab:full} reports the per-instance results, and Fig.~\ref{fig:exp}(a) summarizes the distribution across benchmark suites. At least \FRemovablePercent\% of the originally cyclic e-classes cease to participate in any cycle after lossless pruning, with LD removal alone accounting for a \BenchCycReduction\% reduction. The distribution varies substantially across applications: almost all cyclic classes in FlexC can be made noncyclic, whereas most in Diospyros and E-morphic remain on residual cycles.

Lossless pruning makes \FullAcyclicAfter{} of the \BenchCyclic{} cyclic e-graphs entirely acyclic. Of these, \FullAcyclicAfterLD{} become acyclic after LD removal alone. Two Tensat instances, \texttt{resnet50} and \texttt{nasrnn}, additionally require RCD removal. These instances can be extracted exactly without any acyclicity constraints.

\textbf{Which cycles must remain?} Residual cycles are certified in \FullResidualCertified{} e-graphs: the dependency graphs induced by certified root-live e-nodes alone already contain cycles. By Theorem~\ref{thm:level}, any deletion-only acyclic restriction, including the type constructed by XEG, must exclude at least one legal extraction in each of these instances.

For Tensat \texttt{nasrnn}, the contracted SAT model proves that no unclassified alternative can occur in any legal extraction. Exactly \num{\NasRnnRootDead} e-nodes are root-context-dead, and the \num{\NasRnnRootLive} root-live e-nodes induce an acyclic graph. Its \num{\NasRnnCyclicAfterLD} classes on cycles after LD removal therefore all become noncyclic. Certified lossless deletions account for a median of \FullCyclicMedianReduction\% of the e-nodes per originally cyclic instance, reaching \FullMaxReduction\% on \FullMaxReductionName.

\textbf{Completeness of root-context analysis.} The root-context analysis fully classifies \FExactGraphs{} of the \FCyclicGraphs{} instances that remain cyclic after LD removal. Tensat \texttt{vgg} has the only partial classification, with \FUnknownNodes{} unclassified e-nodes and a certified residual cycle. Sampled topological orders certify \FPtwoShare\% of the certified root-live e-nodes, and exact solver queries certify the remainder. This separates the inexpensive certification of realizable structures from the harder task of proving contextual non-realizability.

\begin{table}[t]
\caption{Exact extraction with CP-SAT on the 58 real e-graphs containing at most 25{,}000 e-nodes and on BoolE \texttt{mul32map}. Order: number of conditional order constraints. Opt.: instances reported optimal within 120\,s. Time: median runtime over instances reported optimal on both $G$ and $G_1$. DFS-CB: instances proved infeasible (none), instances with a worsened optimum among those with known optima (worse), and the maximum relative cost increase (gap).}
\label{tab:extract}
\centering\scriptsize\setlength{\tabcolsep}{1.9pt}
\begin{tabular}{@{}lrrrrrrrrrr@{}}
\toprule
& & \multicolumn{2}{c}{Order} & \multicolumn{2}{c}{Opt.} & \multicolumn{2}{c}{Time (s)} & \multicolumn{3}{c}{DFS-CB}\\
\cmidrule(lr){3-4}\cmidrule(lr){5-6}\cmidrule(lr){7-8}\cmidrule(l){9-11}
Suite & \#G & $G$ & $G_1$ & $G$ & $G_1$ & $G$ & $G_1$ & none & worse & gap\,\%\\
\midrule
BoolE & 3 & 31{,}732 & 3{,}620 & 3 & 3 & 12.85 & 8.99 & 2 & 1/1 & 17.3 \\
Diospyros & 10 & 60 & 60 & 10 & 10 & 0.03 & 0.03 & 0 & 0/10 & 0.0 \\
E-Syn & 12 & 53{,}042 & 19{,}658 & 5 & 6 & 37.75 & 29.02 & 9 & 1/1 & 1.5 \\
FlexC & 14 & 156{,}610 & 33{,}634 & 14 & 14 & 1.09 & 0.46 & 0 & 6/14 & 28554.3 \\
IMpress & 1 & 0 & 0 & 1 & 1 & 0.49 & 0.50 & 0 & 0/1 & 0.0 \\
MaxSAT & 6 & 0 & 0 & 6 & 6 & 0.05 & 0.05 & 0 & 0/6 & 0.0 \\
E-morphic & 1 & 2{,}744 & 2{,}736 & 1 & 1 & 50.39 & 39.54 & 1 & 0/0 & -- \\
Rover & 9 & 56{,}594 & 30{,}700 & 6 & 5 & 7.36 & 0.77 & 2 & 0/4 & 0.0 \\
Tensat & 3 & 13{,}851 & 11{,}787 & 3 & 3 & 14.25 & 14.34 & 0 & 0/3 & 0.0 \\
\midrule
Total & 59 & 314{,}633 & 102{,}195 & 49 & 49 & 0.82 & 0.46 & 14 & 8/40 & 28554.3 \\
\bottomrule
\end{tabular}
\end{table}

\subsection{Q3: Effect on Exact Extraction}

\textbf{Model reduction.} Lossless pruning reduces the size of the exact extraction model. Across all \BenchTotal{} real e-graphs, LD removal decreases the number of conditional order constraints from \num{\XAcycTotalZero} to \num{\XAcycTotalOne}, a reduction of \XAcycReduction\%. All \FullAcyclicAfter{} instances made acyclic by lossless pruning can be encoded without order constraints. The post-LD model counts above include the \FullAcyclicAfterLD{} instances that become acyclic at that stage.

\textbf{Solving performance.} The overall runtime improvement is modest (Table~\ref{tab:extract} and Fig.~\ref{fig:exp}(b)). CP-SAT reports optimality on \XEZeroOpt{} instances before pruning and \XEOneOpt{} after pruning. One instance reaches optimality only before pruning and another only afterward. Across the \XBothOpt{} instances reported optimal on both graphs, the median per-instance speedup is \XSpeedupMedian.

A clearer benefit appears on BoolE \texttt{mul32map}: the extraction time decreases from \XBoolEMulTimeZero\,s on $G$ to \XBoolEMulTimeOne\,s after LD removal and to \XBoolEMulTimeTwo\,s on $G_2$, whose extraction model requires no order variables. Thus, lossless pruning can substantially simplify particular instances, although model reduction does not necessarily translate into a uniform solver speedup.

\textbf{Cost of semantic analysis.} SCC-local LD removal completes on every real e-graph, with a median runtime of \BenchMedianLDSeconds\,s and a maximum of \BenchSlowestSeconds\,s on \texttt{\BenchSlowestName} (\BenchSlowestNodes{} e-nodes). The whole-graph variant of \textsc{LocalPrune} times out on \XScaleWholeTimeout{} instances at 600\,s. Among completed runs, the largest ratio of whole-graph to SCC-local runtime is \XScaleMaxRatio. Fig.~\ref{fig:exp}(c) illustrates the importance of localizing the analysis to SCCs. These preprocessing costs are reported separately from extraction times.

\subsection{Q4: What Deletion-Only Cycle Breaking Loses}\label{sec:q4}

\textbf{Lossy baseline.} We compare lossless pruning against DFS-based cycle breaking (DFS-CB), a simple heuristic in the spirit of deleting one e-node per detected cycle~\cite{tensat}. Starting from $R$, DFS-CB deletes any e-node whose child class is already on the current DFS stack, thereby breaking cycles in the root-reachable dependency graph.

\textbf{Loss of legal extractions.} On the \XLossySmallGraphs{} small e-graphs in the baseline study, of which \SmallResidualGraphs{} contain residual cycles, DFS-CB preserves \XLossySolKeptPercent\% of the legal extractions in aggregate. Across 100 random cost vectors per graph, it raises the minimum cost or makes extraction infeasible in \XLossyOptLostPercent\% of trials. The maximum finite relative cost increase is \XLossyMaxGap\%. On real e-graphs, DFS-CB deletes \num{\XBaseDeletedLive} certified root-live e-nodes across \XBaseDeletedLiveGraphs{} instances. These results directly confirm that heuristic cycle breaking can eliminate realizable computational structures.

\textbf{Loss of solution quality and feasibility.} The consequences extend beyond reducing the number of alternatives. DFS-CB leaves no legal extraction on \XBaseInfeasible{} of the \XSolveCount{} evaluated instances, including both evaluated BoolE multipliers after technology mapping. Among the \XBaseComparable{} instances with known optima in both versions, DFS-CB worsens the optimum on \XBaseGapGraphs{} instances. The largest gap occurs in FlexC, where the extracted cost increases from 35 to 10{,}029.

These results illustrate the distinction between removable and residual cycles: eliminating dead structures preserves the entire extraction space, whereas breaking residual cycles necessarily sacrifices legal alternatives and may degrade optimality or even feasibility.

\section{Discussion}

\paragraph{Feasibility versus Optimality.}
Our classification is independent of the extraction cost
model and preserves the entire space of legal extractions.
However, a residual cycle represents feasible topological
choices rather than necessarily beneficial ones. Under a
specific cost model, some root-live e-nodes may never
participate in an optimal extraction. This raises the
question of whether additional cycles can be safely
removed through cost-aware analysis without sacrificing
optimality.

\paragraph{Beyond Deletion-Only Simplification.}
Theorem~\ref{thm:level} establishes the limit of lossless cycle removal
by e-node deletion, rather than a fundamental limitation
of e-graph representation. Residual cycles may arise
because incompatible dependency orders are compactly
encoded in shared e-classes. Alternative representations,
such as context-dependent class splitting, may separate
these orders while preserving all legal extraction choices.
The challenge is to eliminate cyclic dependencies without
sacrificing DAG sharing or excessively increasing the
representation size.

\section{Conclusion}
Not all e-graph cycles are equal. Some disappear when extraction-dead e-nodes are removed, without sacrificing any legal extraction; others persist because they encode incompatible dependency orders among individually legal DAGs. We characterize these two phenomena through semantic liveness and establish a correspondence between legal extractions and B-hyperpaths, enabling lossless cycle analysis using established hypernetwork algorithms.
Our experiments show that many cyclic dependencies in real e-graphs can be eliminated losslessly, reducing the size of exact extraction models, while heuristic cycle breaking may sacrifice legal solutions, optimality, or even feasibility. Efficient root-context analysis on large cyclic e-graphs and lossless representations of residual topological choices remain important directions for future work.

\clearpage
\bibliographystyle{ACM-Reference-Format}
\bibliography{references}
\end{document}